\documentclass[a4paper,fleqn]{cas-dc}

\usepackage[utf8]{inputenc}
\usepackage{amsmath,amssymb}

\usepackage{graphicx}
\usepackage{float}  
\usepackage{subcaption}
\usepackage{booktabs}
\usepackage{tabularx}
\usepackage{threeparttable}
\usepackage{multirow}
\usepackage{siunitx}
\newcolumntype{Y}{>{\raggedright\arraybackslash}X}
\usepackage{tikz}
\usetikzlibrary{positioning,arrows.meta,fit,backgrounds}
\usepackage[numbers,sort&compress]{natbib}

\begin{document}
\let\WriteBookmarks\relax
\shorttitle{G4PLASMA}
\shortauthors{G.A.P. Cirrone et al.}

\title[mode=title]{G4PLASMA: A Modular Extension of Geant4 for Charged-Particle Transport in Plasmas}

\author[1,2,3]{G.A.P. Cirrone}[orcid=0000-0001-5733-9281]
\fnmark[\noexpand\textdagger]
\ead{pablo.cirrone@eli-laser.eu}
\ead{pablo.cirrone@lns.infn.it}

\author[1,4,5]{A. Hassan}
\fnmark[\noexpand\textdagger]

\author[1]{L. Pandola}
\author[1]{A. Sciuto}
\author[6]{A. Saim}
\author[5]{J.P. Hansen}

\affiliation[1]{organization={INFN-LNS, Istituto Nazionale di Fisica Nucleare, Laboratori Nazionali del Sud},city={Catania},country={Italy}}
\affiliation[2]{organization={Extreme Light Infrastructure ERIC},city={Dolní Brežany},country={Czech Republic}}
\affiliation[3]{organization={Centro Siciliano di Fisica Nucleare e Struttura della Materia (CSFNSM)},city={Catania},country={Italy}}
\affiliation[4]{organization={Dipartimento di Fisica e Astronomia ``Ettore Majorana'', Universit\`a degli Studi di Catania},city={Catania},country={Italy}}
\affiliation[5]{organization={Department of Physics and Technology - University of Bergen},country={Norway}}
\affiliation[6]{organization={INFN, Istituto Nazionale di Fisica Nucleare Section of Padova},city={Padova},country={Italy}}
\nonumnote{\textsuperscript{\textdagger}\,
These authors contributed equally to this work.}

\begin{abstract}
Geant4 is a widely used Monte Carlo toolkit for simulating particle transport and interactions in matter, but its standard stopping power models do not explicitly account for plasma state-dependent effects such as temperature, ionisation state and collective response. This work presents a roadmap for extending Geant4 to plasma-aware charged-particle
transport while preserving its modular process--model architecture. As an implementation step, the modified Li--Petrasso (MLP) stopping power model is integrated as a continuous energy loss model within the Geant4 electromagnetic (EM) framework. The implementation separates the Geant4 electromagnetic-model interface from the numerical kernel responsible for evaluating the MLP stopping power under prescribed plasma conditions. 

Pointwise numerical verification is performed against an independent MATLAB implementation for alpha particles in deuterium--tritium (D--T) and proton-boron-11 ($p$--$^{11}$B) plasmas, and for protons in D--T plasma. An additional transport-level benchmark compares the energy loss of protons traversing a 1~mm fully ionised hydrogen plasma layer with an independent MATLAB calculation based on the continuous slowing down approximation. Both comparisons show close numerical agreement under the investigated conditions.

The present work establishes a basis for incorporating additional plasma stopping-power models and for the future development of more general material- and region-based plasma-state descriptions.
\end{abstract}


\maketitle

\section{Introduction}
Simulation of the transport of charged particles in plasmas is of fundamental importance in a wide range of applications, including inertial confinement fusion (ICF) \citep{meyertervehn1998}, magnetic confinement fusion (MCF) \citep{dudson2012}, laboratory astrophysics \citep{woolsey2004} and high-energy-density (HED) physics \citep{drake2010}. In such environments, fast ions and alpha particles deposit energy into matter through processes that depend strongly on plasma density, temperature, degree of ionization and collective EM effects. These mechanisms play a central role in plasma heating, burning plasma propagation, ion transport and the diagnostics of plasma parameters.

Several theoretical and numerical approaches have been developed to describe stopping power in ionized matter. These include kinetic formulations based on the Boltzmann \citep{cercignani1988} and Lenard--Balescu equations \citep{benedict2012}, as well as dielectric response formalisms \citep{ichimaru2018}.

Recent comparative studies have also examined different charged particle stopping models for fusion plasmas \cite{hassan2026}.
Recent work has also characterized plasma response regimes to assess the applicability of stopping power models in ($D$--$T$) and ($p$--$^{11}$B) fusion scenarios \cite{hassan2026regime}.

Among the stopping power models used for fusion plasmas, the Li--Petrasso (LP) formulation \cite{li1993} provides a computationally efficient
description of charged particle energy loss through binary Coulomb
collisions and collective plasma effects. A modified parameterisation
of the LP model \cite{zylstra2019} has subsequently been developed for improved applicability to fusion plasma conditions. In this work, this MLP formulation is selected as the plasma-specific stopping model to be integrated into Geant4.

A variety of computational tools are available for modelling ion--matter interactions and charged particle transport. Binary collision approximation codes such as SRIM/TRIM \citep{robinson1994,ziegler2008} are extensively used for ion transport and stopping power calculations in cold condensed materials, but they do not describe collective plasma response or temperature-dependent plasma stopping mechanisms. General-purpose Monte Carlo transport codes, including FLUKA \citep{ferrari2005fluka,bohlen2014fluka} and Geant4 \citep{agostinelli2003,allison2006,allison2016}, provide comprehensive particle transport capabilities, realistic three-dimensional geometries, secondary particle production, scoring and detector response simulation.

Recent studies by Li et al. \cite{li2026transport,li2026deposition} have implemented the modified Li--Petrasso (MLP) theory in Geant4 to investigate charged-particle transport and energy deposition in fusion-relevant plasmas. Their implementation treats electronic and ionic stopping contributions through separate models associated with the corresponding Geant4 electromagnetic processes. In contrast, the present work focuses on a modular integration of the total MLP stopping power through a single \texttt{G4VEmModel} interface coupled to an independent numerical kernel, while retaining the standard Geant4 energy-loss infrastructure.
 
Conversely, Particle-In-Cell (PIC) \citep{pritchett2003} frameworks such as Smilei \citep{derouillat2018}, WarpX \citep{vay2018}, EPOCH \citep{smith2021} and VPIC \citep{bird2021} provide self-consistent descriptions of laser plasma and beam plasma interactions, including collective EM phenomena, but are generally optimized for plasma dynamics rather than detailed Monte Carlo particle transport or detector response simulations. 

Radiation hydrodynamics codes employed in HED and fusion research, including HYDRA \citep{marinak2001}, FLASH \citep{fryxell2000}, MULTI \citep{ramis1988multi} and DRACO \citep{radha2005draco}, also incorporate plasma stopping power models, although they are mainly focused on the macroscopic evolution of the plasma.
The present work implements and numerically verifies the MLP stopping power model within the Geant4 EM framework. 

Simulation of the transport of charged particles in plasmas is also directly relevant to the experimental programme pursued within the INFN-plasma stopping power (PSP) Committee V (CSN5) project~\cite{PSP}, in which plasma stopping power studies (PSPS) are being pursued in two complementary regimes. The first concerns ion stopping power in the hydrogen-filled plasma-discharge capillary of the I-LUCE (INFN-Laser indUCEd Radiation Production) facility~\cite{ ILUCE1, I-LUCE4} at the Istituto Nazionale di Fisica Nucleare--Laboratori Nazionali del Sud (INFN-LNS). Within the Optics and PlAsma Laboratory (OPAL) framework~\cite{Arjmand-FATA}, the capillary system is investigated through electrical characterization~\cite{Arjmand_circuit}, diagnostic~\cite{Arjmand_Diagnostics}, and circuit-level modelling of the discharge~\cite{Arjmand_IEEE}, and it provides the target medium for the PSP ion-stopping measurements. The second regime broadens this benchmarking programme towards fusion-relevant plasmas aligned with the requirements of the European high-power laser fusion research facility (HiPER+RF)~\cite{Batani2011,Batani2023, FUSION}. These activities motivate the availability of a general-purpose Monte Carlo transport capability able to describe charged-particle energy loss under plasma conditions, which is the subject of the present work.

The verification cases comprise alpha particles with kinetic energies ranging from 0.1 to 200~MeV in homogeneous, fully ionised D--T and $p$--$^{11}$B plasmas at $T_e = T_i = 0.1$, 1 and 20~keV and $\rho = 10~\mathrm{g\,cm^{-3}}$. Proton stopping is additionally examined over the same kinetic energy range in D--T plasma at $T_e = T_i = 5~\mathrm{keV}$ and $\rho = 418~\mathrm{g\,cm^{-3}}$. These cases define the numerical verification domain investigated here and are not intended to represent universal validity limits of the MLP formalism.

In addition to these pointwise tests, a transport-level benchmark compares the energy loss of protons traversing a 1~mm fully ionised hydrogen plasma slab, as calculated by Geant4 and by an independent MATLAB integration within the continuous slowing down approximation (CSDA).

Geant4 is one of the most advanced and versatile Monte Carlo toolkits for particle transport in matter, providing comprehensive electromagnetic and hadronic physics models, realistic three-dimensional geometry descriptions and detailed detector response capabilities \citep{agostinelli2003,allison2006,allison2016}. Although it was not originally conceived for the description of matter in the plasma state, its modular and object-oriented architecture allows both material properties and physics models to be extended within the existing transport framework. This flexibility makes Geant4 a suitable platform for the implementation of plasma-specific ion energy-loss models, which are not currently included in the standard Geant4 electromagnetic physics library.

The objective of this work is to establish a modular approach for incorporating plasma-specific charged-particle stopping-power models into the
standard Geant4 electromagnetic framework. The modified Li--Petrasso formulation is implemented through a concrete model derived from \texttt{G4VEmModel}, with a numerical kernel separated from the Geant4-facing interface. The implementation is verified through both pointwise stopping-power comparisons and a transport-level benchmark against independent MATLAB calculations.

The G4PLASMA implementation has been formally accepted by the Geant4 Collaboration for integration into a forthcoming official Geant4 release. The integration process is currently ongoing, including the development and submission of the first unit test within the Geant4 framework. Beyond the numerical implementation of the MLP formulation, the main contribution of this work is the development of a modular, maintainable and extensible software architecture for plasma-specific stopping-power models within the standard Geant4 electromagnetic framework. This represents an initial step towards extending the official Geant4 physics capabilities to plasma environments.
 
\section{Geant4-EM framework for plasma stopping}
\label{sec:geant4_framework}

The Geant4 electromagnetic (EM) package is based on a process--model
architecture in which particle transport is separated from the physical
description of individual interactions. All Geant4 physics processes derive
from the common \texttt{G4VProcess} interface, while the common infrastructure
for charged particle energy loss is provided by
\texttt{G4VEnergyLossProcess}. The latter manages the initialisation and use of stopping power, cross section, range and inverse range tables and provides
the interface between EM physics and the Geant4 tracking kernel
\cite{allison2006}.

The physical description associated with an EM process is
delegated to one or more models derived from \texttt{G4VEmModel}. Consequently,
the implementation of a new stopping power formalism does not in general
require the introduction of a new transport process. A dedicated model may instead be associated with an existing energy loss process, while the standard Geant4 machinery continues to manage the construction and use of the corresponding physics tables and the transport of the particle through the
geometry.

This mechanism is used by the standard charged hadron and ion ionisation
processes, \texttt{G4hIonisation} and \texttt{G4ionIonisation}. Different EM models can be associated with these processes according to particle type and energy range. Examples include the
\texttt{G4BraggModel} and \texttt{G4BraggIonModel} \citep{geant4devguide2021} at low projectile energies and Bethe–Bloch-based descriptions at higher energies. Additional models are available for specific material conditions and energy domains.

The stopping power models currently distributed with Geant4 are primarily
formulated for conventional, neutral, gaseous, or condensed materials. The standard material description contains elemental composition, mass density, physical state, temperature, pressure and conventional ionisation properties. These quantities are sufficient for the standard stopping models but do not completely specify the physical state required by
a plasma stopping power calculation. In an ionised medium, ion stopping may depend not only on elemental composition and mass density but also on quantities such as the free electron density, electron and ion temperatures, ionisation state, screening length and collective plasma response. Depending on the density and temperature
regime, electron degeneracy and other non-ideal plasma effects may also become relevant. These quantities enter explicitly into plasma stopping power formalisms and must therefore be available to the model performing the energy loss calculation. This strategy is applied to the MLP stopping power formalism. The standard Geant4 ionisation and transport
infrastructure is retained, while the stopping power calculation is delegated to a plasma-specific EM model described in the following
section.
\section{Implementation of the MLP model in Geant4}
\label{sec:implementation}

\subsection{Software architecture}

The \texttt{G4PLASMA} implementation uses a Geant4-facing model, \texttt{G4PSPModifiedLiPetrassoModel}, derived from \texttt{G4VEmModel}, to provide the standard interface required by the Geant4 energy loss process. The numerical evaluation of the MLP stopping power formalism is implemented in \texttt{G4PSPModifiedLiPetrassoKernel}, which is called by the Geant4-facing model during the evaluation of the stopping power.

This separation allows the MLP numerical formulation to remain independent of the Geant4 tracking and energy-loss infrastructure, while the \texttt{G4VEmModel} interface provides the coupling to the existing electromagnetic processes. Consequently, the plasma-specific stopping calculation can be incorporated without introducing a dedicated transport process or modifying the Geant4 tracking kernel.

The main software components adopted for the release are:

\begin{itemize}

\item \texttt{G4PSPModifiedLiPetrassoModel}, derived from
      \texttt{G4VEmModel}, which provides the Geant4-facing interface between the EM energy loss process and the numerical MLP stopping calculation;

\item \texttt{G4PSPModifiedLiPetrassoKernel},  a numerical class
      that constructs the plasma field species and evaluates the binary and collective contributions of the MLP stopping power formalism;

\item \texttt{G4PlasmaParameters}, which contains the plasma state
      information required by the stopping calculation;

\item \texttt{G4PlasmaPhysics}, which configures the plasma stopping model and
      associates it with the relevant Geant4 ionisation processes.

\end{itemize}

\begin{figure*}[!htbp]
  \centering
  \includegraphics[width=0.98\textwidth]{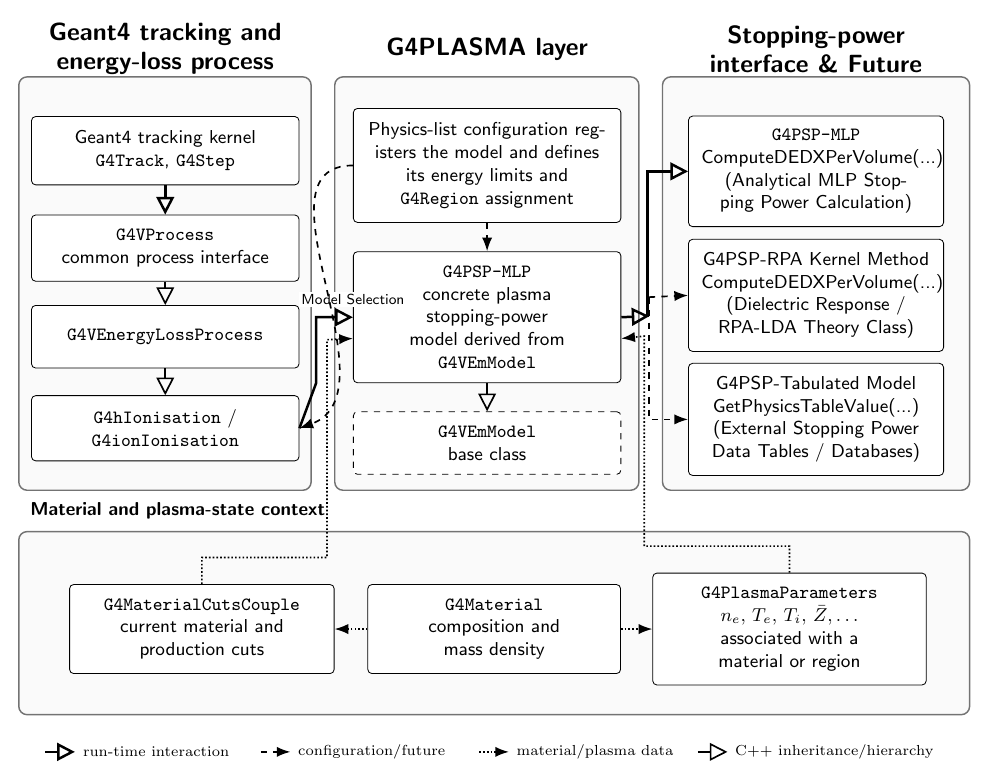}
\caption{Software architecture of the current \texttt{G4PLASMA} implementation.
The concrete G4PSP-MLP implementation comprises
\texttt{G4PSPModifiedLiPetrassoModel}, derived from
\texttt{G4VEmModel}, which provides the interface to the Geant4 EM energy loss infrastructure and
\texttt{G4PSPModifiedLiPetrassoKernel}, which performs the numerical MLP stopping power calculation called by the model. Plasma state parameters are currently supplied explicitly to the model and passed to
the numerical kernel, which constructs the species-resolved plasma state.
The plasma-specific model is associated with the designated plasma region, while standard Geant4 EM models remain applicable outside that region. The generalized material/region-based plasma state interface shown in the figure is reserved for future development.}
  \label{fig:G4PLASMA_Architecture}
\end{figure*}

The corresponding software architecture is shown in
Fig.~\ref{fig:G4PLASMA_Architecture}.

The plasma state is currently maintained explicitly by
\texttt{G4PSPModifiedLiPetrassoModel} and propagated to the numerical MLP component through setter methods. The plasma model is associated with the designated plasma region, while standard
Geant4 EM models remain applicable outside that region. This implementation provides a basis for future development of a generalized plasma state interface in which quantities such as \(n_e\), \(T_e\), \(T_i\), mean ionisation state and
species composition can be associated explicitly with a material or Geant4 region. Such an extension could be implemented through the Geant4 extended material mechanism, allowing the relevant plasma state
information to be associated with the corresponding material or region.

\begin{table}[!htbp]
\centering
\caption{Main software components of the
\texttt{G4PLASMA} implementation of the MLP
stopping-power model.}
\label{tab:g4plasma_classes}

\footnotesize
\renewcommand{\arraystretch}{1.15}

\begin{tabularx}{\columnwidth}{@{}p{1.8cm}Y@{}}
\toprule

\multicolumn{2}{@{}l}{
\texttt{G4PSPModifiedLiPetrassoModel}} \\
\midrule
Base class &
\texttt{G4VEmModel} \\

Responsibility &
Geant4-facing interface between the
energy-loss process and the MLP
calculation. \\

Main methods &
\texttt{Initialize},
\texttt{ComputeDEDXPerVolume},
\texttt{SampleSecondaries} \\

\midrule
\multicolumn{2}{@{}l}{
\texttt{G4PSPModifiedLiPetrassoKernel}} \\
\midrule
Type &
Numerical-kernel class \\

Responsibility &
Numerical evaluation of the MLP
stopping-power contributions. \\

Main method &
\texttt{ComputeStoppingPower} \\

\midrule
\multicolumn{2}{@{}l}{
\texttt{G4PlasmaParameters}} \\
\midrule
Type &
Data object \\

Responsibility &
Storage and propagation of plasma-state
parameters required by the stopping
model. \\

Main methods &
Accessors and setters \\

\midrule
\multicolumn{2}{@{}l}{
\texttt{G4PlasmaPhysics}} \\
\midrule
Type &
Physics-list component \\

Responsibility &
Configuration of the MLP model and
association with the standard Geant4
ionisation processes. \\

Main method &
\texttt{ConstructProcess} \\

\bottomrule
\end{tabularx}
\end{table}

\subsection{Geant4-facing stopping power model}

The model has a configurable lower and upper projectile energy limit, defined through the
\texttt{SetLowEnergyLimit} and \texttt{SetHighEnergyLimit}.

The principal interface used for the continuous stopping calculation is
\begin{verbatim}
G4double ComputeDEDXPerVolume(
    const G4Material* material,
    const G4ParticleDefinition* particle,
    G4double kineticEnergy,
    G4double cutEnergy);
\end{verbatim}

The projectile properties required by the MLP calculation are configured for the model during initialisation, while the current projectile kinetic energy is supplied by the Geant4 EM energy loss framework for each evaluation of \texttt{ComputeDEDXPerVolume()}. The model passes these inputs, together with the plasma state parameters, to the numerical kernel to evaluate the MLP stopping power. In simplified form, the central operation performed by the model is

\begin{verbatim}
G4double stopping =
    fMLPKernel->ComputeStoppingPower(
        kineticEnergy,
        projectileZ,
        projectileA);
\end{verbatim}

where \texttt{projectileZ} and \texttt{projectileA} represent the projectile
charge and mass parameters required by the MLP calculation. The numerical
kernel returns a positive stopping power magnitude.

The present MLP implementation provides a pure continuous energy loss contribution and does not generate discrete secondary particles. Accordingly, \texttt{SampleSecondaries()} performs no operation in the current model. Explicit secondary production is outside the scope of this implementation.

The verification presented in this work therefore concerns the continuous
mean stopping power component described by the MLP formalism.

\subsection{Plasma-state representation}

The plasma stopping calculation requires state information in addition to the projectile properties supplied by Geant4. In the present implementation, these quantities are maintained by
\texttt{G4PSPModifiedLiPetrassoModel} and passed to \texttt{G4PSPModifiedLiPetrassoKernel} through the model interface. The current implementation considers homogeneous plasma states. The
primary external parameters are the plasma composition, mass density
and temperature. From these inputs, the numerical kernel constructs the
individual field species and evaluates their corresponding number densities and charge states. 

This implementation includes ($D$--$T$) and ($p$--$^{11}$B) plasmas. For ($D$--$T$), the stopping calculation contains electron, deuteron and triton field species. For ($p$--$^{11}$B), electrons, protons and boron ions are included.

For the transport benchmark described in Section~\ref{sec:transport_verification}, a fully ionised hydrogen plasma is also considered, with electrons and protons as field species. The benchmark conditions assume complete ionisation and the electron density is obtained from charge neutrality.
Both plasma mixtures are equimolar, with $n_{\mathrm{D}} = n_{\mathrm{T}}$ and $n_p = n_{\mathrm{B}}$, respectively.

Internally, each plasma constituent is represented by a compact structure
containing the quantities required by the stopping calculation, conceptually.

\begin{verbatim}
class FieldSpecies {
    G4String name;
    G4double Z;
    G4double A;
    G4double mass;
    G4double numberDensity;
    G4double temperature;
    G4bool   isElectron;
};
\end{verbatim}

The stopping calculation can consequently be formulated as a sum over field
species rather than as a plasma-specific expression hard-coded for each
target composition.

A conventional Geant4 material remains associated with the plasma volume so
that the medium participates normally in the geometry and tracking hierarchy.
The plasma quantities required specifically by the MLP stopping calculation
are supplied independently of the conventional cold matter ionisation
parameters associated with \texttt{G4Material}.
In the present implementation,
the externally specified plasma temperature, mass density and composition are maintained by the Geant4-facing stopping model and propagated to the numerical MLP kernel through setter methods. These parameters are provided as inputs to the MLP stopping power calculation during model initialisation and the resulting stopping power values are subsequently used by the Geant4 EM infrastructure to construct the corresponding energy loss tables. 

\subsection{Numerical implementation of the MLP stopping kernel}

The numerical implementation of the MLP formalism is
contained in \texttt{G4PSPModifiedLiPetrassoKernel}.
For each field species, the kernel evaluates the quantities entering the MLP formalism, including the plasma frequency, screening length relative to projectile–species velocity, Coulomb logarithm, modified Chandrasekhar function and collective stopping contribution.

Electron degeneracy is accounted for through an effective electron temperature defined as

\begin{equation}
T_{e,\mathrm{eff}} =
T_e \frac{F_{3/2}(\eta)}{F_{1/2}(\eta)},
\end{equation}

where $F_j$ denotes the Fermi--Dirac integral of order $j$ and $\eta=\mu/(k_B T_e)$ is the dimensionless chemical potential.

The chemical potential is evaluated using an approximation expressed in terms of the degeneracy parameter $\Theta=T_e/T_F$, where

\begin{equation}
T_F =
\frac{\hbar^2}{2m_e k_B}
(3\pi^2 n_e)^{2/3}.
\end{equation}

For ion species, the effective temperature is equal to the physical temperature.

The modified Chandrasekhar function entering the binary contribution is evaluated as
\begin{equation}
G(x_{tf}) =
\mu(x_{tf}) -
\frac{m_f}{m_t}
\left[
\frac{d\mu(x_{tf})}{dx_{tf}}
-
\frac{\mu(x_{tf})+d\mu(x_{tf})/dx_{tf}}
{\ln\Lambda_{tf}}
\right],
\end{equation}
where
\begin{equation}
\mu(x) =
\frac{\sqrt{\pi}}{2}\,
\operatorname{erf}(\sqrt{x})
-
\sqrt{x}\,e^{-x},
\qquad
\frac{d\mu(x)}{dx} = \sqrt{x}\,e^{-x}.
\end{equation}

The dimensionless variable $x_{tf}$ is defined as
\begin{equation}
x_{tf} = \frac{v_t^2}{v_f^2},
\qquad
v_f = \sqrt{\frac{2k_B T_{f,\mathrm{eff}}}{m_f}},
\end{equation}

where $v_t$ is the projectile velocity, $m_t$ and $m_f$ are the projectile and field-species masses, respectively, and $T_{f,\mathrm{eff}}$ is the effective field-species temperature. For ions, $T_{f,\mathrm{eff}}=T_f$.

In the numerical implementation, when
$\ln\Lambda_{tf}\leq 10^{-6}$, the function is set
to $G(x_{tf})=\mu(x_{tf})$.

The collective contribution is evaluated for each plasma
species using modified Bessel functions of the second kind:
\begin{equation}
C_f(v_t) =
\xi_f K_0(\xi_f)K_1(\xi_f),
\qquad
\xi_f = \frac{\omega_{pf}\lambda_{Df}}{v_t},
\end{equation}
where $\omega_{pf}$ and $\lambda_{Df}$ are the plasma
frequency and screening length associated with field
species $f$, respectively.

The total stopping power is obtained by summing the
binary and collective contributions over all plasma
species:

\begin{equation}
S_{\mathrm{MLP}} \equiv -\frac{dE}{dx}
=
\sum_f
\frac{Z_t^2 e^2 \omega_{pf}^2}{v_t^2}
\left[
G(x_{tf})\ln\Lambda_{tf}
+
C_f(v_t)
\right].
\end{equation}

Both contributions are evaluated for electron and ion field species.

The plasma frequency of a field species $f$ is evaluated as

\[
\omega_{pf}^{2}
 =
\frac{4\pi n_f (Z_f e)^2}{m_f},
\]

where $n_f$, $Z_f$ and $m_f$ are its number density, charge
state and mass respectively.

The implementation distinguishes the electron screening length from the
screening length containing the response of all field species. The latter
is evaluated according to

\[
\frac{1}{\lambda_D^2}
 =
\sum_f
\frac{4\pi n_f (Z_f e)^2}
     {k_{\mathrm B} T_f},
\]

with the effective electron temperature substituted where required by the
degeneracy treatment.

For a projectile interacting with field species $f$, the minimum interaction scale contains both classical and quantum contributions.

\[
p_{\min}
 =
\sqrt{
\left(
\frac{|Z_t Z_f|e^2}
     {m_r u^2}
\right)^2
+
\left(
\frac{\hbar}
     {2m_r u}
\right)^2
},
\]

where $m_r$, $Z_t$ and $u$ are reduced mass, charge state and the effective relative velocity.

The effective relative velocity is evaluated as
\[
u = \frac{v_f}{\sqrt{\pi}} e^{-\chi^2}
+ v_t \left(1+\frac{1}{2\chi^2}\right)
\operatorname{erf}(\chi),
\]
where $\chi=v_t/v_f$. In the numerical implementation, $\chi$ is bounded from below by $10^{-8}$.

The Coulomb logarithm is then calculated as

\[
\ln\Lambda
 =
\frac{1}{2}
\ln
\left[
1+
\left(
\frac{\lambda_D}{p_{\min}}
\right)^2
\right].
\]

The species-dependent contribution is formed from the binary term, described through the modified Chandrasekhar function and the collective contribution.
The numerical structure of the calculation is schematically represented by

\begin{verbatim}
for (const auto& species : fieldSpecies) {

    G4double omega =
        CalculatePlasmaFrequency(species);

    G4double lnLambda =
        CalculateCoulombLogarithm(
            vProjectile,
            species,
            projectileMass,
            projectileCharge);

    G4double G =
        CalculateChandrasekharG(
            x, species.mass,
            projectileMass,
            lnLambda);

    G4double collective =
        CalculateCollectiveTerm(
            vProjectile, species);

    totalDEDX +=
               (prefactor *
                 (G*lnLambda + collective));
}
\end{verbatim}

The kernel performs its internal numerical calculation using CGS quantities.

\subsection{Integration with the Geant4 energy loss processes}

The plasma model is configured and installed through
\texttt{G4PlasmaPhysics}. Standard Geant4 EM physics is constructed, after which the existing ionisation processes of the selected charged particles are retrieved from their process managers.

In the present implementation, the plasma stopping model is configured for
protons, alpha particles, deuterons, tritons, $^3$He ions and
\texttt{G4GenericIon}. Rather than introducing a second ionisation process,
\texttt{G4PlasmaPhysics} locates the existing \texttt{hIoni} or
\texttt{ionIoni} and associates the plasma model.

This design is a central feature of the implementation. \texttt{G4PLASMA} does not introduce an independent transport mechanism and does not duplicate the standard Geant4 charged particle ionisation process. Instead, it supplies a new EM model to the existing energy loss infrastructure.

For the proton transport benchmark presented in Section~\ref{sec:transport_verification}, the electromagnetic stopping-power tables were configured using 1000 bins per energy decade. Spline interpolation was disabled for the proton \texttt{G4hIonisation} process, and the MLP model was assigned an energy range from 50~keV to 100~MeV.

The standard Geant4 infrastructure subsequently constructs and manages the associated range and inverse range tables and uses them during particle tracking. The stopping power tables analysed in this work are therefore generated within Geant4 from the values returned by \texttt{G4PSPModifiedLiPetrassoModel} (MLP); they are not pre-calculated MLP tables subsequently imported into the simulation.

The MLP stopping power includes energy transfer to both plasma electrons and ions. Therefore, a separate contribution from the standard Geant4 \texttt{G4NuclearStopping} process must not be added when the MLP model is used, since this would lead to double counting of the ion-related energy loss. In the proton transport benchmark presented in Section~\ref{sec:transport_verification}, \texttt{G4NuclearStopping} was disabled accordingly.

The implementation is verified at both the numerical kernel level and the integrated Geant4 model level. The numerical kernel is compared directly with an independent implementation of the same equations, while the stopping power values returned through \texttt{G4PSPModifiedLiPetrassoModel} are subsequently compared with the same reference calculations. This verification is applied in the
following section using an independent MATLAB implementation of the MLP formalism. All tests reported in this work were performed using Geant4 version 11.3.2.

\section{Numerical Verification of the Geant4 Implementation}
\label{sec:verification}

\subsection{Pointwise verification of the MLP stopping power}
\label{sec:pointwise_verification}

The purpose of the present comparison is to verify that the MLP formulation has been transferred correctly into the Geant4 EM framework. The Geant4 and MATLAB implementations evaluate the same physical model using the same constants, plasma parameters, species compositions and projectile energy grids.

The comparison tests several components of the implementation, including the numerical translation of the MLP equations into C++, the handling of physical units, the construction of the plasma field species, the use of projectile mass and charge and the numerical coupling between the MLP kernel and the Geant4 EM model interface.

The verification was performed for homogeneous ($D$--$T$) and ($p$--$^{11}$B) plasmas. Alpha particle stopping powers were evaluated at \(T_e=T_i=0.1,\ 1,\) and \(20\) keV and \(\rho=10\ {\rm g\,cm^{-3}}\). An additional verification case was considered for proton stopping in a ($D$--$T$) plasma at \(T_e=T_i=5\) keV and \(\rho=418\ {\rm g\,cm^{-3}}\).

For all seven plasma configurations, the stopping power was evaluated over the projectile kinetic energy range from 0.1 to 200 MeV, using 2000 sampled energy points. For clarity of presentation, Figures 2–4 display selected projectile-energy intervals, whereas the quantitative comparisons reported in Table 2 are evaluated over the full 0.1–200 MeV range.

For each projectile energy, the signed relative difference between the stopping powers calculated by Geant4 and MATLAB is defined as (Equation \ref{eq:relative_difference}):

\begin{equation}
\delta(E) = \left(
\frac{S_{\mathrm{G4}}(E)-S_{\mathrm{MATLAB}}(E)}
{S_{\mathrm{MATLAB}}(E)}
\right)
\label{eq:relative_difference}
\end{equation}

where $S_{\mathrm{G4}}(E)$ and $S_{\mathrm{MATLAB}}(E)$ denote the stopping
powers calculated at projectile energy $E$ by the Geant4 and MATLAB
implementations, respectively.


\begin{figure*}[p]
\centering
\includegraphics[width=\textwidth]{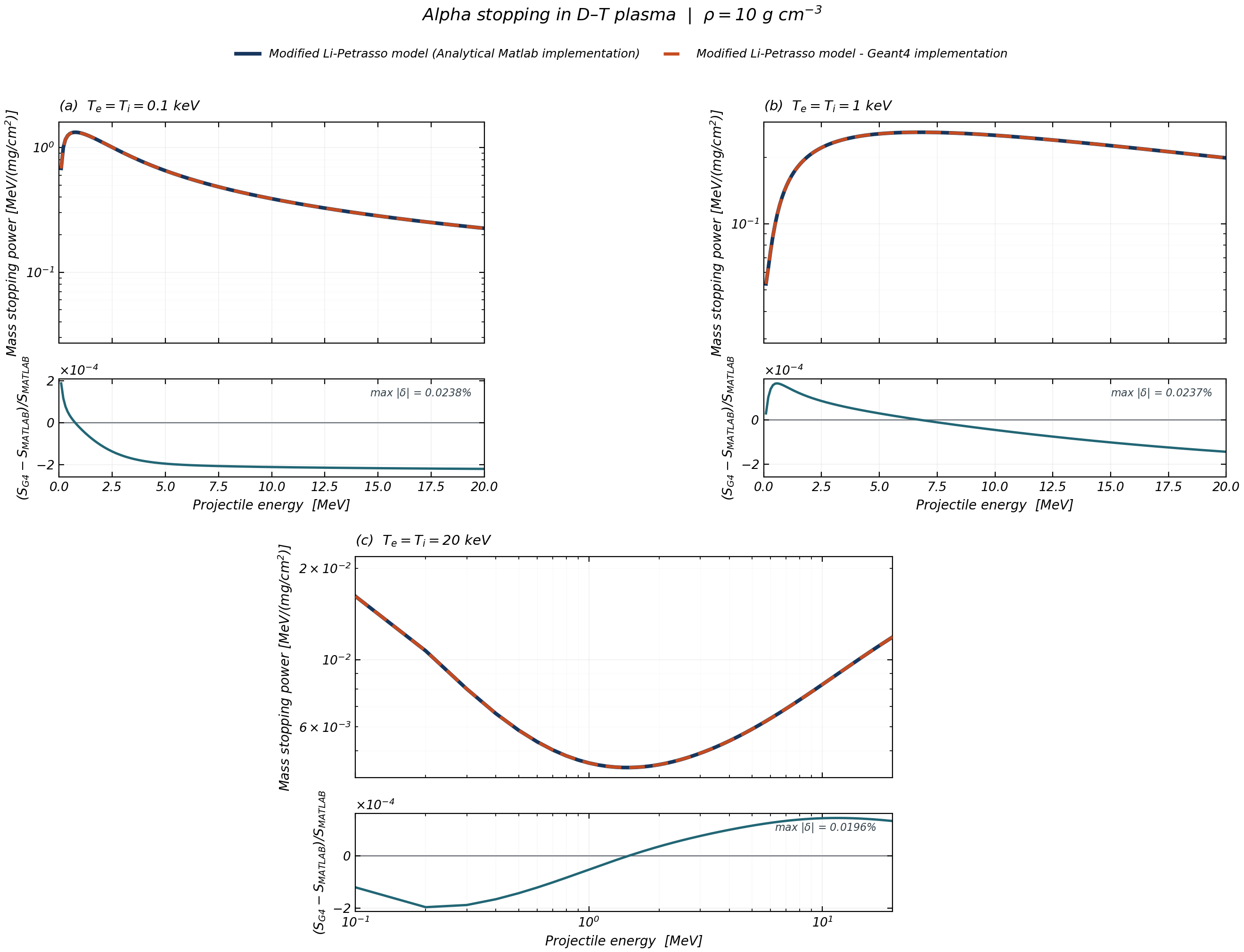}

\caption{
Numerical verification of the Geant4 implementation of the MLP stopping power model for alpha particles in a homogeneous ($D$--$T$) plasma. Panels (a)--(c) correspond to $T_e=T_i=0.1$, $1$ and $20~\mathrm{keV}$, respectively, at $\rho=10~\mathrm{g\,cm^{-3}}$.
The upper part of each panel compares the stopping powers obtained with
the Geant4 and independent MATLAB implementations, while the lower part
shows their signed relative difference according to
Eq.~(\ref{eq:relative_difference}).
}
\label{fig:verification_grid_DT}
\end{figure*}


\begin{figure*}[p]
    \centering
    \includegraphics[width=0.72\textwidth]{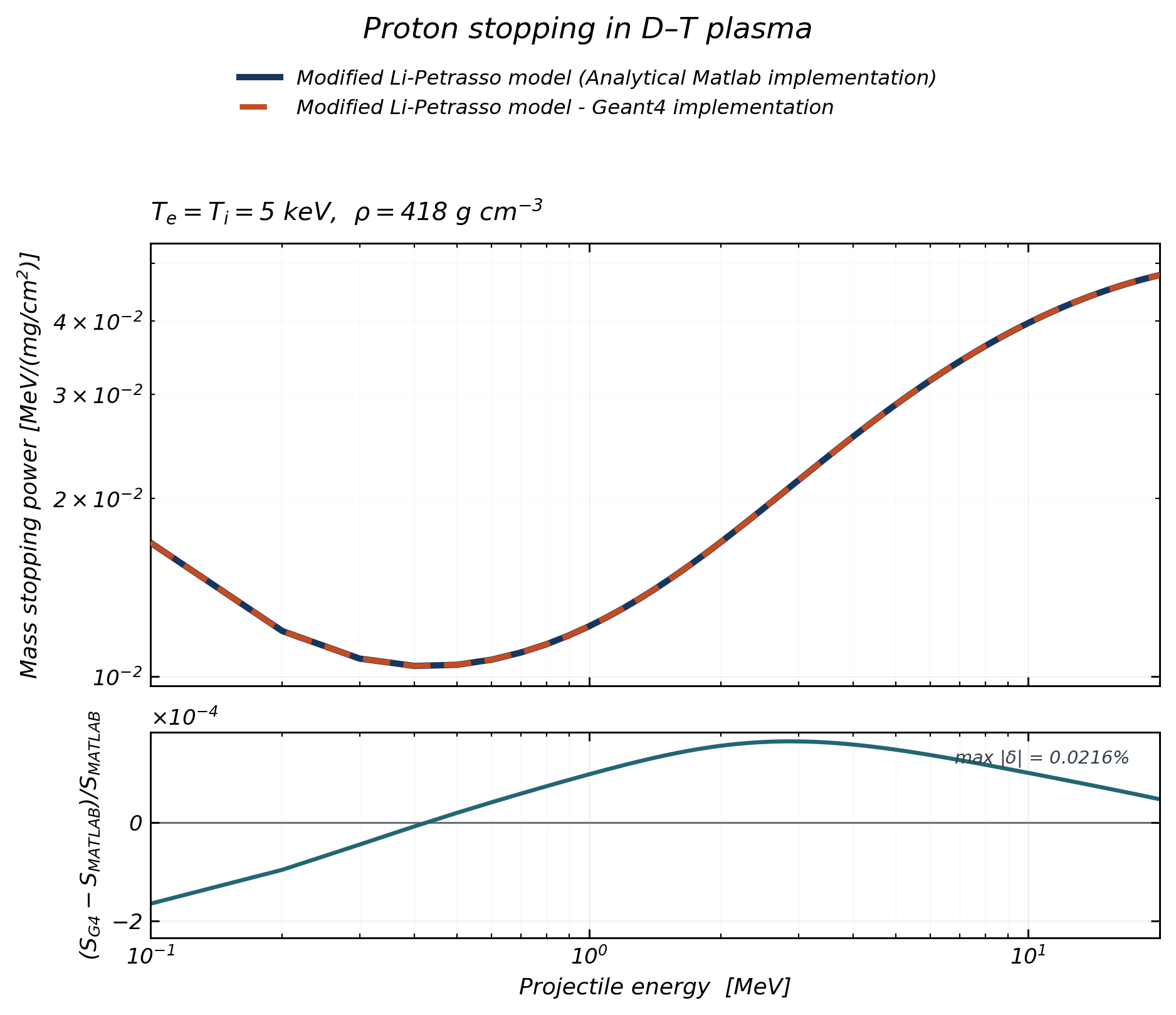}

    \caption{
    Numerical verification of the Geant4 implementation of the MLP stopping power model for protons in high-density ($D$--$T$) plasma.
    The calculation corresponds to $T_e=T_i=5~\mathrm{keV}$ and $\rho=418~\mathrm{g\,cm^{-3}}$. The upper panel compares the stopping powers obtained with Geant4 and MATLAB, while the lower panel shows their signed relative difference
    according to Eq.~(\ref{eq:relative_difference}).
    }
    \label{fig:verification_DT_proton}
\end{figure*}


\begin{figure*}[p]
\centering
\includegraphics[width=\textwidth]{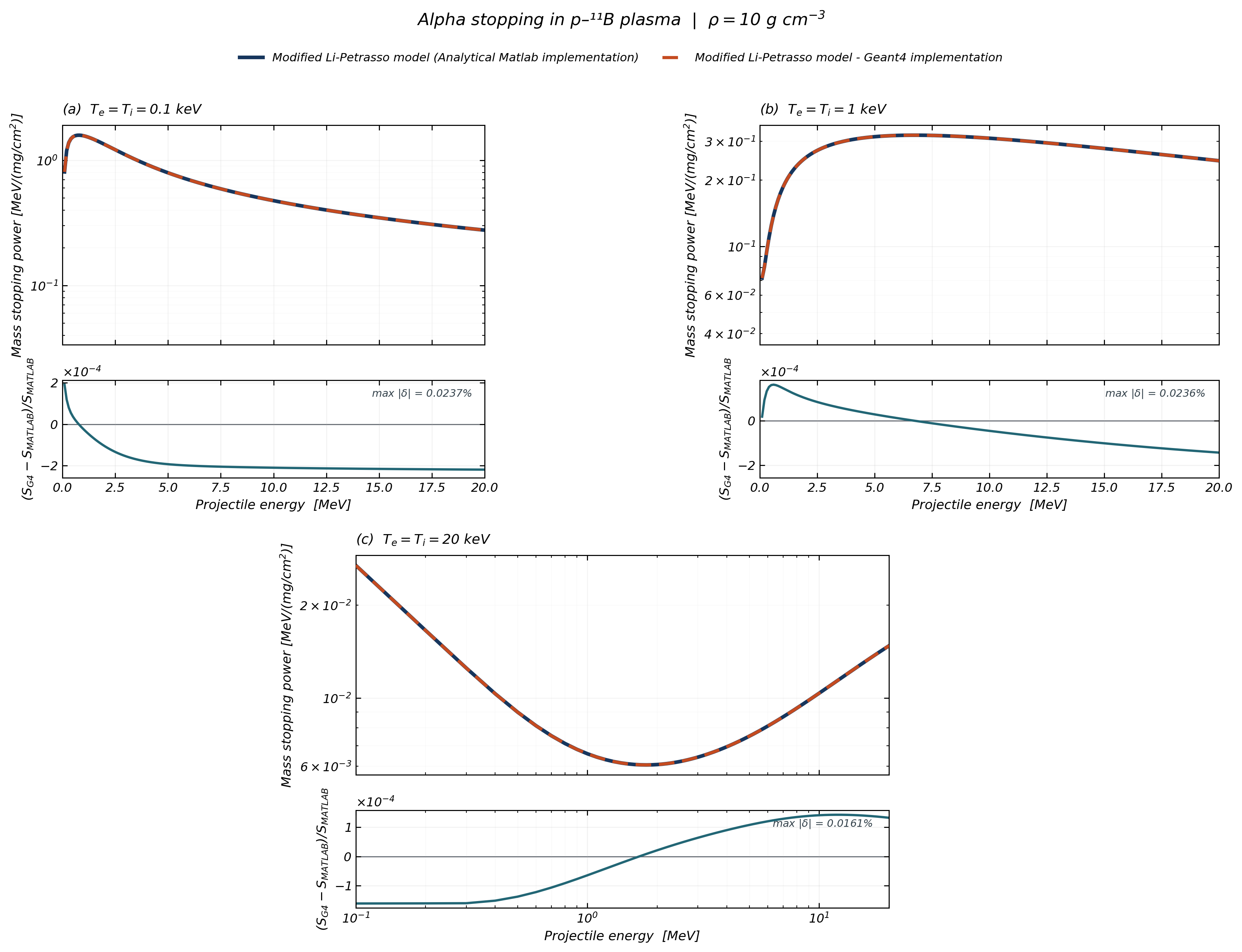}

\caption{
Numerical verification of the Geant4 implementation of the MLP stopping power model for alpha particles in homogeneous ($p$--$^{11}$B) plasma. Panels (a)--(c) correspond to $T_e=T_i=0.1$, $1$ and $20~\mathrm{keV}$ respectively, at $\rho=10~\mathrm{g\,cm^{-3}}$.
The upper part of each panel compares the stopping powers obtained with
the Geant4 and independent MATLAB implementations, while the lower part
shows their signed relative difference according to
Eq.~(\ref{eq:relative_difference}).
}
\label{fig:verification_grid_pB}
\end{figure*}

The corresponding quantity is plotted in the lower panels of
Figures~\ref{fig:verification_grid_DT}--\ref{fig:verification_grid_pB}. The Geant4 and MATLAB implementations show close numerical agreement over the investigated projectile energies and plasma conditions.

A quantitative comparison of the two numerical implementations is reported in Table~\ref{tab:mlp_pointwise_comparison}.
For each plasma configuration, the maximum absolute
relative difference, $\max|\delta|$, is evaluated
over the $N=2000$ sampled projectile energies.
The root-mean-square (RMS) relative difference
is defined as
\begin{equation}
\delta_{\mathrm{RMS}} =
\sqrt{\frac{1}{N}\sum_{i=1}^{N}
\delta(E_i)^2}.
\end{equation}
Both quantities are expressed as percentages
in the table.

The energies $E_{\mathrm{peak,M}}$ and
$E_{\mathrm{peak,G4}}$ identify the positions
of the maximum stopping power calculated by
MATLAB and Geant4, respectively, within the
sampled energy interval.
The relative difference between the corresponding
peak stopping-power values is defined as
\begin{equation}
\Delta S_{\mathrm{peak}} =
\frac{S_{\mathrm{peak,G4}}-
S_{\mathrm{peak,M}}}
{S_{\mathrm{peak,M}}}.
\end{equation}
This quantity is also expressed as a percentage
in the table.

\begin{table*}[t]
\centering
\footnotesize
\setlength{\tabcolsep}{3.5pt}
\caption{Numerical comparison of MLP stopping powers obtained
with Geant4 and MATLAB. The maximum absolute relative difference
and RMS are evaluated over all sampled energies. Peak energies
refer to maxima on the sampled energy grid;
$\Delta S_{\mathrm{peak}}$ is the relative difference
between the two peak values.}
\label{tab:mlp_pointwise_comparison}
\begin{tabular}{lrrrrr}
\hline
Configuration
& $\max|\delta|$ (\%)
& RMS (\%)
& $E_{\mathrm{peak,M}}$ (MeV)
& $E_{\mathrm{peak,G4}}$ (MeV)
& $\Delta S_{\mathrm{peak}}$ (\%) \\
\hline
D--T ($\alpha$), $T=0.1$ keV, $\rho=10$ g/cm$^3$
& 0.0237653 & 0.0229724 & 0.8 & 0.8 & -0.0004191 \\

D--T ($\alpha$), $T=1$ keV, $\rho=10$ g/cm$^3$
& 0.0237048 & 0.0219267 & 6.7 & 6.7
& $5.59958\times 10^{-5}$ \\

D--T ($\alpha$), $T=20$ keV, $\rho=10$ g/cm$^3$
& 0.0196169 & 0.00673138 & 134.8 & 134.7
& $-2.44479\times 10^{-7}$ \\

D--T ($p$), $T=5$ keV, $\rho=418$ g/cm$^3$
& 0.0215938 & 0.0148314 & 33.4 & 33.4
& $1.93374\times 10^{-6}$ \\

p--$^{11}$B ($\alpha$), $T=0.1$ keV, $\rho=10$ g/cm$^3$
& 0.0237116 & 0.0228972 & 0.8 & 0.8
& -0.000281637 \\

p--$^{11}$B ($\alpha$), $T=1$ keV, $\rho=10$ g/cm$^3$
& 0.0236499 & 0.0218644 & 6.7 & 6.7
& $4.55259\times 10^{-5}$ \\

p--$^{11}$B ($\alpha$), $T=20$ keV, $\rho=10$ g/cm$^3$
& 0.0161433 & 0.00664832 & 0.1 & 0.1
& -0.0161433 \\
\hline
\end{tabular}
\end{table*}

The results in
Table~\ref{tab:mlp_pointwise_comparison}
demonstrate a high level of numerical consistency
between the Geant4 and MATLAB implementations
across the seven plasma configurations investigated.
The maximum absolute relative difference over all
14,000 compared data points is
$2.38\times10^{-4}$ (0.0238\%),
observed for alpha particles in D--T plasma
at $T_e=T_i=0.1$~keV and a projectile
energy of 200~MeV.
The RMS relative differences range from
0.00665\% to 0.02297\%, indicating that
the numerical agreement extends across
the investigated energy intervals.

The comparison of the stopping-power maxima
provides an additional assessment of the
consistency of the calculated curves.
The sampled peak energies coincide in six
of the seven configurations.
For alpha particles in D--T plasma at
$T_e=T_i=20$~keV, the peak positions differ
by only 0.1~MeV, corresponding to one
interval of the sampled energy grid.
The relative differences between the peak
stopping-power values are below 0.001\%
in six configurations.

The largest peak-value difference, 0.01614\%,
occurs for alpha particles in p--$^{11}$B
plasma at 20~keV.
In this case, however, the maximum stopping
power is located at the lower boundary of the
investigated energy interval (0.1~MeV).
The reported peak energy therefore represents
the maximum of the sampled data and should
not be interpreted as the position of an
independently resolved stopping-power maximum.

These comparisons constitute numerical verification of
the Geant4 implementation rather than physical validation
of the underlying MLP stopping-power model. Since both
implementations evaluate the same theoretical formulation,
their agreement supports the consistency of the equations,
physical constants, plasma parameters and numerical
procedures implemented within the Geant4 framework.
Validation of the physical model will require comparisons
with independent experimental measurements, while
comparisons with alternative stopping-power theories
will provide complementary assessments of its applicability
and limitations. These investigations are left for
future work.

\subsection{Transport-level verification in a finite plasma target}
\label{sec:transport_verification}

To extend the pointwise verification of the MLP stopping-power model to particle transport, an additional benchmark was performed by simulating the energy loss of protons traversing a finite plasma target. The Geant4 geometry consists of a homogeneous, fully ionised hydrogen plasma slab with transverse dimensions of $10 \times 10~\mathrm{mm}^2$ and a thickness of $1~\mathrm{mm}$, surrounded by vacuum. 

A maximum tracking step length of 0.25~$\mu$m was imposed within the plasma volume through \texttt{G4UserLimits}, with \texttt{G4StepLimiterPhysics} registered in the physics list.

Two plasma number densities were considered, $n_e=n_p=10^{17}$ and $10^{18}~\mathrm{cm^{-3}}$, with uniform electron and ion temperatures of $T_e=T_i=100~\mathrm{eV}$. Monoenergetic protons were directed normally towards the plasma slab, with initial kinetic energies ranging from $0.05$ to $1.00~\mathrm{MeV}$ in increments of $0.01~\mathrm{MeV}$.
The transport-level comparison presented below is restricted
to initial proton energies between 0.10 and 1.00 MeV,
well above the lower activation limit of the MLP model
(50 keV).

In the Geant4 simulation, the MLP stopping-power model was associated with the standard proton ionisation process (\texttt{G4hIonisation}) and activated within the geometrical region containing the plasma target. The standard \texttt{G4NuclearStopping} process was disabled to avoid double counting of the energy transfer to plasma ions, which is already included in the MLP formulation.

For each incident energy and plasma density, 5000 primary protons were simulated. Particle propagation, geometrical boundary crossings and kinetic energy updates were handled by the standard Geant4 tracking and electromagnetic energy-loss infrastructure. Energy-loss fluctuations were disabled to facilitate comparison with the deterministic MATLAB calculation.
The kinetic energies of the primary protons at the entrance and exit of the plasma target were recorded, allowing the mean energy loss across the plasma layer to be determined.

The corresponding MATLAB calculation was performed within the continuous slowing down approximation (CSDA), assuming a straight proton trajectory through the homogeneous plasma layer. The evolution of the proton kinetic energy along the propagation direction was obtained by numerically integrating

\begin{equation}
\frac{dE}{dx} = -S_{\mathrm{MLP}}(E),
\label{eq:transport_csda}
\end{equation}
where $S_{\mathrm{MLP}}(E)$ is the stopping power predicted by the MLP formulation under the specified plasma conditions. The equation was integrated from $x=0$ to $x=1~\mathrm{mm}$, with the initial condition $E(0)=E_0$, using the adaptive Runge--Kutta solver \texttt{ode45}. Relative and absolute tolerances of $10^{-10}$ and $10^{-13}~\mathrm{MeV}$, respectively, were adopted.

The MLP stopping power was evaluated directly at the instantaneous proton kinetic energy during the numerical integration, without interpolation of precomputed stopping-power tables. The total energy loss was then calculated as $\Delta E_{\mathrm{MATLAB}}=E_0-E(L)$, where $L=1~\mathrm{mm}$ is the plasma thickness.

To quantify the agreement between the two transport calculations, the ratio between the mean energy loss obtained with Geant4 and the corresponding energy loss calculated with MATLAB was defined as

\begin{equation}
R(E_0) =
\frac{\langle \Delta E_{\mathrm{Geant4}}(E_0) \rangle}
{\Delta E_{\mathrm{MATLAB}}(E_0)},
\label{eq:transport_ratio}
\end{equation}

where the Geant4 energy loss is averaged over the simulated primary protons. A value of $R(E_0)=1$ indicates exact agreement between the two approaches, while deviations from unity quantify the relative difference in the predicted energy loss.

\begin{figure*}[p]
    \centering
    \includegraphics[width=0.72\textwidth]{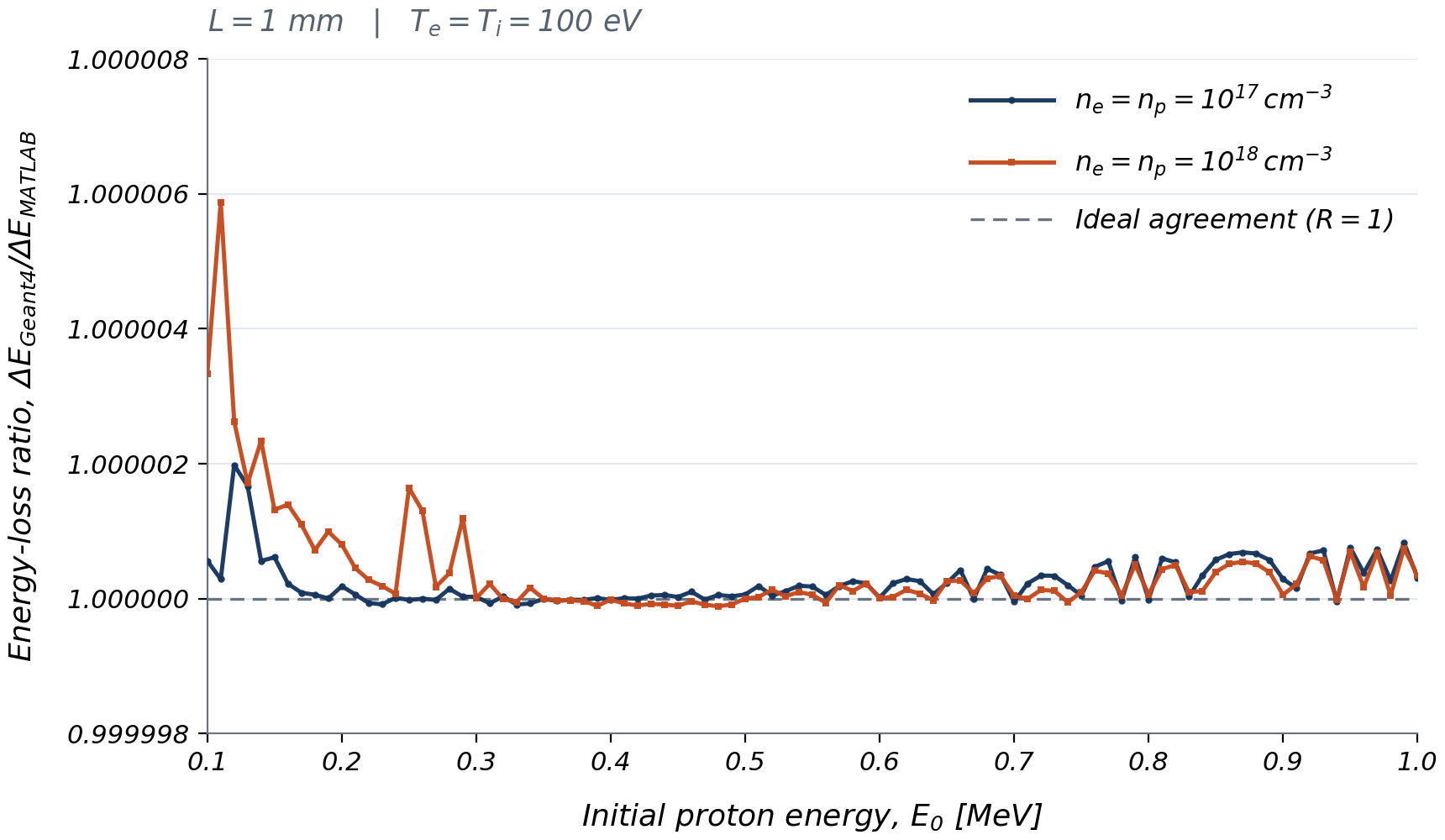}
\caption{
Comparison of the proton energy loss calculated
with Geant4 and MATLAB for a homogeneous, fully
ionised hydrogen plasma slab of thickness
$L=1~\mathrm{mm}$, with
$T_e=T_i=100~\mathrm{eV}$ and number densities
$n_e=n_p=10^{17}$ and $10^{18}~\mathrm{cm^{-3}}$.
The ratio
$R(E_0)=\langle\Delta E_{\mathrm{Geant4}}\rangle/
\Delta E_{\mathrm{MATLAB}}$
is shown as a function of the initial proton
kinetic energy. The Geant4 results were obtained
using the MLP stopping-power model with the
standard \texttt{G4NuclearStopping} process
disabled to avoid double counting of energy
transfer to plasma ions. The horizontal dashed
line represents ideal agreement ($R=1$).
}

    \label{fig:G4-MATLAB_RATIO}
\end{figure*}

Figure~\ref{fig:G4-MATLAB_RATIO} shows the energy-loss ratio between the Geant4 transport simulation and the independent MATLAB CSDA calculation as a function of the initial proton kinetic energy. 
The results show a very close agreement between the two approaches for both plasma densities, with the energy-loss ratio remaining extremely close to unity over the investigated energy range. Small residual differences are observed, particularly at the lowest proton energies, where the deviations become more pronounced for the higher plasma density.

The agreement demonstrates that the MLP stopping-power model, when integrated into the standard Geant4 particle transport framework, reproduces with high numerical consistency the energy loss obtained through direct integration of the same physical formulation.

In the Geant4 configuration adopted for this benchmark, the MLP model accounts for the energy transfer to both plasma electrons and ions.
Accordingly, the standard \texttt{G4NuclearStopping} process is disabled to ensure that the ion-related stopping contribution is included only once.

The close agreement between the Geant4 and MATLAB calculations therefore provides a transport-level verification of the MLP implementation within the standard Geant4 electromagnetic framework, demonstrating numerical consistency between the particle tracking approach and the independent deterministic integration of the same stopping-power formulation.
 
\section{Outlook and future developments}
\label{sec:outlook}

The implementation presented in this work represents a step toward a more general Geant4 framework for charged particle transport in plasma and warm dense matter environments. The present version deliberately focuses on the integration and numerical verification of a single plasma stopping power
formalism under stationary plasma conditions. Several extensions are foreseen at both the software architecture level and in the physical models available to the user.

This development concerns the representation of the plasma state. In the present implementation, the quantities required by the stopping calculation
are obtained before EM initialisation and propagated to the plasma stopping
model. A more general architecture could associate these properties directly
with the material description. Geant4 provides an extended material
mechanism through \texttt{G4ExtendedMaterial} and
\texttt{G4VMaterialExtension}, which allows additional material state information to be attached to a material and retrieved by specialised
physics models. A dedicated plasma material extension could therefore provide a standard interface to quantities such as
\[
n_e,\qquad
T_e,\qquad
T_i,\qquad
\bar{Z},
\]
together with species-resolved densities, ionisation states and additional thermodynamic or transport quantities required by individual plasma models.
Different materials or geometrical regions could then represent different
local density, temperature, composition, or ionisation conditions, allowing
piecewise approximations to spatially non-uniform plasmas. This capability
would be particularly relevant to laser-driven targets, inertial confinement
fusion configurations and warm dense matter experiments, where projectiles
may cross regions characterised by substantially different thermodynamic states.

A major direction concerns the extension of the available stopping physics.
The MLP formalism implemented in the present work is particularly relevant
to the plasma conditions considered here. Other physical regimes may require
different descriptions, including alternative plasma stopping theories such
as the Brown--Preston--Singleton formulation \cite{brown2005}. Dielectric
response models and approaches based on the random phase approximation and
local density approximations are also relevant candidates for future implementation \cite{co2023, wang1998, ichimaru2018, golovkin2022,
mehlhorn2020}. Such models are of particular interest for warm dense matter,
where free and bound electron contributions, electron degeneracy, screening
and correlation effects may all affect projectile energy loss.

The software architecture can accommodate these extensions through different implementation strategies, depending on the physical formulation. Each stopping-power model could be implemented as an independent class derived from \texttt{G4VEmModel}, with a dedicated numerical kernel where appropriate. Alternatively, numerical components that are genuinely common to several models could be factored into reusable modules. Analytical
models, dielectric response calculations and approaches based on tabulated
stopping-power data \cite{tabulated_geant4, ziegler2010} could therefore
coexist within the framework and be selected according to projectile properties and plasma conditions. A shared numerical kernel is thus an
architectural option rather than a requirement for integrating different
stopping power formalisms.

A first transport-level verification has been performed in the present work by comparing the energy loss of protons traversing a finite hydrogen plasma layer with an independent numerical calculation, as described in Section~\ref{sec:transport_verification}.

Further developments will extend these comparisons to more comprehensive transport observables, including projectile ranges and spatial energy-deposition profiles in finite plasma targets, using independent numerical calculations and, where suitable data are available, experimental measurements.
Such studies will provide opportunities to assess the consistency of the implementation for additional transport observables and, when experimental data are available, to investigate the physical validity of the underlying stopping-power models. Maintaining a clear distinction between numerical verification of the implementation and validation against experimental observables will remain central to the development strategy.

Projectile charge state evolution represents another important future extension. The present MLP implementation uses a fixed projectile charge
in the stopping calculation. In partially ionised or dense plasma environments, however, electron capture and loss processes may lead to a
charge state that evolves during transport. A future \texttt{G4PLASMA}
implementation could investigate the coupling between plasma-specific
charge state models and the stopping power calculation, allowing the projectile charge used by the stopping model to evolve consistently along the track.

The present implementation also treats the MLP stopping power as a continuous energy loss contribution. This approach is appropriate for the objective of the present work, namely the implementation and verification of the mean stopping power within the Geant4 energy loss framework. Future developments may investigate more differential descriptions of energy
transfer, including the explicit treatment of secondary particle production
where the underlying plasma model provides the information required to
separate continuous and discrete interactions consistently.

Time-dependent plasma conditions represent a further level of development.
An approach could use a sequence of externally generated hydrodynamic
or kinetic snapshots, with each snapshot simulated as an independent Geant4 configuration. This would allow particle transport to be evaluated at different stages of plasma evolution without requiring the Geant4
tracking kernel itself to solve the plasma dynamics. More advanced coupling
strategies may subsequently be investigated, although self-consistent evolution of the plasma state in response to energy deposited by transported particles remains beyond the scope of the present implementation.

Together, these developments are intended to evolve \texttt{G4PLASMA} from
the initial MLP implementation presented here into a modular plasma transport extension in which different material states and stopping-power descriptions
can be used within the standard Geant4 geometry, tracking, scoring and
detector simulation environment.

\section{Conclusion}

The MLP stopping-power model has been integrated into the Geant4 EM process--model architecture as a concrete \texttt{G4VEmModel} implementation. The model supplies plasma state-dependent $dE/dx$ values to the standard Geant4 energy-loss infrastructure, which constructs and manages the associated transport tables. Pointwise comparison with an independent MATLAB implementation verifies the numerical translation for the ($D$--$T$), ($p$--$^{11}$B), alpha particle and proton cases examined here. An additional transport-level benchmark, based on proton energy loss through a finite hydrogen plasma layer, demonstrates close numerical agreement between Geant4 particle transport and an independent deterministic integration of the same MLP formulation. The present implementation assumes homogeneous or region-wise fixed plasma states; self-consistent time evolution is outside its scope. Future work will address experimental validation, alternative stopping theories and controlled coupling to richer plasma state descriptions.

\section*{Declaration of competing interests}

The authors declare that they have no known competing financial interests or personal relationships that could have appeared to influence the work reported in this paper.

\section*{Authorship contribution statement}

G.A.P. Cirrone: Conceptualization, Methodology, Software, Validation, Formal analysis, Investigation, Data curation, Visualization, Writing – original draft, Supervision, Project administration, Funding acquisition.

A. Hassan: Conceptualization, Methodology, Software, Validation, Formal analysis, Investigation, Data curation, Visualization, Writing – original draft.

L. Pandola: Software, Validation, Formal analysis, Writing -- review and editing.

A. Sciuto: Software, Validation, Writing -- review and editing.

J.P. Hansen: Supervision.

S. Ali: Software.

\section*{Data and code availability}

The Geant4 implementation presented in this work has been
accepted for integration into a forthcoming official Geant4
release and will be made available through the official
Geant4 software repository.

The numerical data required to reproduce the figures
presented in this article are stored in a dedicated GitHub
repository (\url{https://github.com/cirrone/G4PLASMA_Paper}).
The MATLAB and Geant4 codes used in this study will be
added to the repository upon request from editors and reviewers.
The repository will be made publicly available upon
publication of this article.

\section*{Acknowledgements}

This work was partially carried out within the EUROfusion
Consortium, funded by the European Union via the Euratom
Research and Training Programme (Grant Agreement
No.~101052200--EUROfusion). Views and opinions expressed
are those of the author(s) only and do not necessarily
reflect those of the European Union or the European
Commission; neither can be held responsible for them.

This work benefited from scientific discussions within
the working groups of the EUROfusion HiPER+ project.

The authors acknowledge COST Action CA21128-PROBONO
``PROton BOron Nuclear fusion: from energy production
to medical applicatiOns'', supported by COST (www.cost.eu),
for financial support towards travel and scientific
exchange activities.

The authors acknowledge financial support from the FUSION
(2023--2026) and PSP (Plasma Stopping Powers, 2027--2029)
projects, both funded by the INFN National Scientific
Committee V (Interdisciplinary Research).

This work was carried out within the research activities
of the I-LUCE research infrastructure at INFN-LNS.

The funding organisations had no direct role in the
study design, data collection, analysis and interpretation,
preparation of the manuscript, or decision to submit
the article for publication.

\section*{Declaration of generative AI and AI-assisted
technologies in the manuscript preparation process}

During the preparation of this work, the authors used
ChatGPT to assist with manuscript editing and technical
review. After using this tool, the authors reviewed and
edited the content as needed and take full responsibility
for the content of the published article.

\end{document}